\documentclass{jaa}
\usepackage{natbib}
\usepackage{longtable}
\usepackage{multirow}
\usepackage[dvipsnames]{xcolor}
\usepackage[normalem]{ulem}
\usepackage{graphicx}

\chardef\us=`\_

\begin{document}\sloppy
\title{One year of Solar Low Energy X-ray Spectrometer (SoLEXS) on Board Aditya-L1: Performance and Brief Science Results}

\author{K. Sankarasubramanian\textsuperscript{1, 2}, Abhilash R. Sarwade\textsuperscript{1}, Kiran Lakshmipathaiah\textsuperscript{1}, Monoj Bug\textsuperscript{1}, S. Vaishali\textsuperscript{1}, Ankur Kushwaha\textsuperscript{1}, M. C. Ramadevi\textsuperscript{1}, and Smrati Verma\textsuperscript{1}}

\affilOne{\textsuperscript{1}U R Rao Satellite Centre, ISRO, Bengaluru, India. \\}
\affilTwo{\textsuperscript{2}CESSI, IISER-Kolkatta, Kolkatta, India.}

\twocolumn[{
\maketitle
\corres{sankark@ursc.gov.in}

\begin{abstract}
Solar Low Energy X-ray Spectrometer (SoLEXS) on board Aditya-L1 is a Sun-as-a-star soft X-ray spectrometer covering the energy range of 2 to 22 keV. With its spectral resolution ($\approx$ 170 eV at 5.9 keV) better than RHESSI and similar to that of XSM on board Chandrayaan-2, energy coverage larger than earlier flown soft X-ray spectrometer (e.g., XSM on board Chandrayaan-2), and being at Sun-Earth L1 location, SoLEXS has the potential to study solar flares with very high duty cycle ($>$ 95\%). SoLEXS is operational from December 2023, well before the Sun-Earth L1 insertion, and have provided science quality data for more than a year. It has so far detected more than ten thousand flares (above GOES C-class) and provided spectroscopic information for all those flares. The performance of the instrument is studied regularly, using the on-board calibration source, over the period of its operation and found no degradation above the statistical uncertainties (within $\pm$ 10 eV in FWHM of the Mn K-$\alpha$ line at 5.9 keV). The temperature and emission measure obtained from SoLEXS matches well with that of earlier observations during solar maximum period. First Ionization Potential (FIP) bias evolution during a flare indicate the coronal abundances reduces to the photospheric abundance during the peak of the flare and return back to coronal abundances during its decay phase. This result also matches with the earlier studies of FIP bias evolution during flare observations. The flare frequency and rise time distribution are also studied from the SoLEXS flare data. They follow the power law with indices of -2.07 and -1.84 respectively indicating that they follow the fractal-diffusive self-organized criticality model (FD-SOC). The non flaring time quiet coronal plasma parameters are also studied for its temperature and emission measure variations during the current solar maximum. Finally, for the first time, the light curves of SoLEXS' large aperture detector is provided for its potential sensitive light curve analysis for future discussions.  
\end{abstract}
}]

\doinum{12.3456/s78910-011-012-3}
\artcitid{\#\#\#\#}
\volnum{000}
\year{0000}
\pgrange{1--}
\setcounter{page}{1}
\lp{1}

\section{Introduction}

Aditya-L1 is India's first observatory class mission to study the Sun and heliosphere. It was launched on 2 September, 2023 and placed in an orbit around the Sun-Earth Lagrangian 1 (Sun-Earth L1) on January 6, 2024. The observatory consist of seven experiments, out of which four are remote sensing and three are in situ to study the Sun and the local heliospheric environment respectively. After the initial performance verification phase, completed in June 2024, the observatory has been providing a wealth of science data. Aditya-L1 completed one year of science observations in June 2025 and continues to observe the Sun at multiple wavelengths.

Solar Low Energy X-ray Spectrometer (SoLEXS) is one of the remote sensing experiments on board Aditya-L1 \citep{2025SoPh..300...87S}. SoLEXS is designed to carry out Sun-as-a-star spectroscopy in the soft X-ray energy range from 2 to 22 keV with an energy resolution (equivalent to spectral resolution defined in lower energy band) $\approx$ 170 eV at 5.9 keV. The energy resolution defined at the 5.9 keV is due to the available radioactive Fe$^{55}$ calibration source to verify the performance on ground as well as on board. The energy resolution is better than the Reuven Ramaty High Energy Solar Spectroscopic Imager (1 keV at 6 keV; RHESSI; \citeauthor{2002SoPh..210....3L}, \citeyear{2002SoPh..210....3L}; \citeauthor{2002SoPh..210...33S}, \citeyear{2002SoPh..210...33S}) and is equivalent to the current soft X-ray spectroscopic experiments like X-ray Solar Monitor (XSM; \citeauthor{2014AdSpR..54.2021V}, \citeyear{2014AdSpR..54.2021V}) on board Chandrayaan-2 and Miniature X-ray Solar Spectrometer (MinXSS; \citeauthor{2018SoPh..293...21M}, \citeyear{2018SoPh..293...21M}) series from low-Earth orbit. However, with larger energy coverage (up to 22 keV compared to 15 keV for XSM on board Chandrayaan-2 and MinXSS) and also higher duty cycle ($>$ 95\%) compared to XSM and MinXSS, SoLEXS provides a unique data set of statistical significance to unravel the plasma dynamics and the energetics during solar flares especially in the soft X-ray energies.

The major scientific objectives of SoLEXS are:
\begin{itemize}
    \item Coronal heating due to solar flares using spectroscopy to understand the thermal energy content of individual flares \citep{Parker1988}.
    \item Quantitatively study the evolution of coronal abundances during a flare and hence the time resolved first ionization potential (FIP) effect during different flare classes \citep{2021ApJ...909...17L}.
    \item Quantitative study of solar flares and coronal mass ejection (CME) association for flares associated with CME. Also, study causes of solar flares without CMEs.
    \item Solar flare driven prominence eruption studies and its energetics along with the data from Solar ultra-violet imaging telescope (SUIT; \citeauthor{Tripathi2025}, \citeyear{Tripathi2025}) instrument on board Aditya-L1 or any other prominence observations associated with the flare.
\end{itemize}

To meet the above science objectives, SoLEXS is designed with two detectors of different effective area to cater to the large dynamic range (larger than 5 orders in flux) of solar flares. Given that the Sun is in its maximum phase of the 25$^{th}$ solar cycle, only the small aperture detector data is being used currently as the large area detector is in saturation mode due to high count rate and the spectral information has very limited use. The small area detector data provides science quality spectral information which is being utilized currently. In this paper, preliminary observations and science results from the small aperture detector is presented. A section on the performance of large area detector is also mentioned. More details about the scientific objectives of SoLEXS and the instrument configuration can be referred to \cite{2025SoPh..300...87S}. Detailed laboratory and on board calibration of SoLEXS is already published \citep{2025JATIS, 2026SoPh..301...96S}. Section 2 of this paper discusses the performance of SoLEXS so far in orbit. The observations so far carried out by SoLEXS during the past one plus year is briefly provided in Section 3 while Section 4 describes few of solar flares observed with SoLEXS and its capabilities in terms of deriving the plasma properties during flares. Section 5 describes the solar flare plasma parameters derived from SoLEXS during the solar maximum and compares it with that from GOES. The larger aperture detector of SoLEXS though its spectra is piled up due to larger counts during solar maximum, its performance is described, first time in this paper. Finally, the paper concludes with a summary section in Section 7 by bringing out the important conclusions on the performance of SoLEXS based on the last one plus years of observations.

\section{SoLEXS Performance}

The heart of the SoLEXS instrument is its capability to detect individual photon and hence its energy. Silicon drift detector (SDD) is the detector used in SoLEXS due to its one order higher photon count rate capability compared to silicon photo diode. SDDs used in SoLEXS and other similar instruments can detect flux up to about 10$^5$ photons per second. The solar flare photon flux for an A-class flare, at 1 AU and over 1\,--\,10 keV, is typically 10$^{4}$ photons sec$^{-1}$ cm$^{-2}$ whereas for X-class flare it is 5$\times$10$^{7}$ photons sec$^{-1}$ cm$^{-2}$ \citep{2025SoPh..300...87S}. Hence, a single detector with a good signal to noise ratio will not cater to the large dynamic range from below A1.0 class to above X1.0 class flares. Hence, two detectors with an aperture ratio of 1:67 \citep{2025SoPh..300...87S} are used in SoLEXS.

Silicon detectors are prone to radiation damage while operating in space \citep{Shanmugam2015}. Radiation damages of the detector over time are seen as increased leakage current from the device which in turn affects the energy identification of the input photons and hence larger uncertainty in the energy resolution. Hence, one way to detect the radiation damage of the detector over time is to monitor the spectral resolution obtained with the system. SoLEXS is configured with an on board calibration radioactive source which emits Mn K-$\alpha$ and K-$\beta$. The source is covered with a very thin Ti foil to provide fluorescence at Ti K-$\alpha$ and K-$\beta$ energies. The calibrator source count rate is ensured to be very low ($<$ 1 count per second) not to interfere with the source counts.

In order to protect the detector from radiation damage during en route to L1, a one time operating aperture cover mechanism is included in SoLEXS. This is essential in order not to degrade the detectors even before reaching the L1 orbit due to high density charged particles in the Van Allen belt. The satellite passed through the radiation belt several times during the Earth bound manoeuvres. For the detailed instrument configuration of the on board radioactive source as well as the one time operation mechanism, readers are referred to Figure 4 of \cite{2025SoPh..300...87S}.

The aperture mechanism served us to protect the device from any radiation damage during the Earth bound as well as en route to L1. It also helped to calibrate the instrument, for its gain, offset as well as spectral resolution by using the on board calibration source with the aperture door closed during the initial phase operations. 

\begin{figure}
    \centering
    \includegraphics[width=1\linewidth]{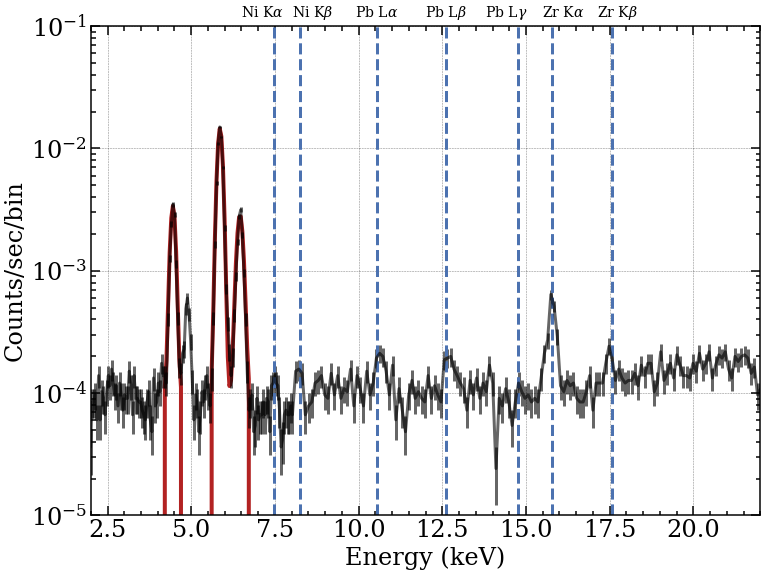}
    \caption{On-board calibration source spectra obtained during the aperture door closed condition and about 48-hours of integration (reproduced Figure 17 of \cite{2025SoPh..300...87S}). The data was obtained over the period from 20 October 2023 to 22 October 2023.}
    \label{fig:precommission_spectra}
\end{figure}

Figure~\ref{fig:precommission_spectra} shows a spectra obtained by integrating forty eight hours of on board observations with the satellite pointing at the Sun with the aperture cover closed. Only the calibration source is shining on the detectors (for both the SDD detectors, simultaneously). The calibration source spectral lines (Mn K-$\alpha$ and K-$\beta$, Ti K-$\alpha$ and K-$\beta$) are clearly visible with high signal to noise ratio. Apart from these lines, there are other instrumental lines which are due to materials used in the detectors (for example Zirconium - Zr, is used as a material for collimator within the detector) and also in the detector printed circuit boards (for example Lead - Pb, is used in soldering the electronics components). With the door closed condition, the obtained gain, offset, and energy resolution for Mn K-$\alpha$ (at 5.9 keV) are 47.52 $\pm$ 0.33 eV; offset {$\approx$} - 87 $\pm$ 39 eV, and 171 $\pm$ 5.9 eV, respectively. Full details of SoLEXS' calibration and its results are available in \cite{2025SoPh..300...87S} and \cite{2025JATIS}.

\begin{figure}
    \centering
    \includegraphics[width=1\linewidth]{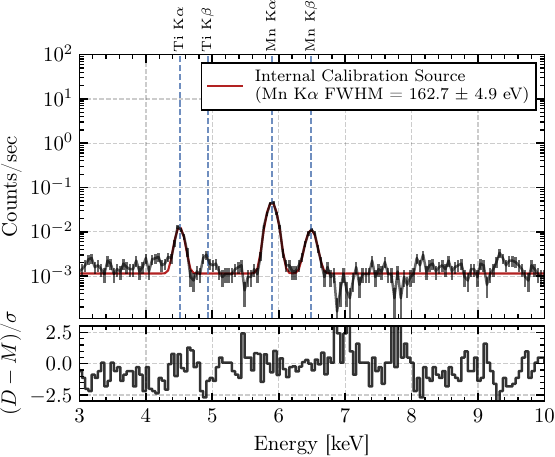}
    \caption{On-board calibration source spectrum observed by SDD2 obtained from long integration of the calibration source. This spectra shows the on board calibration source lines - Mn K-$\alpha$, K-$\beta$ and Ti K-$\alpha$ as data points and the corresponding Gaussian fits as solid lines. The extracted fit parameters of gain, offset, and the resolution at 5.9 keV is also marked on the top of this figure.}
    \label{fig:onboardcal}
\end{figure}

The spectral lines produced by the calibration source are used to monitor SoLEXS performance over time. However, this can be carried out only when the Sun is not in the field of view (FOV) else the solar flux will overwhelm the on board source flux. Aditya-L1 satellite carries out momentum dumping operation once in every month. Momentum dumping is carried out in order to maintain its attitude control by releasing the excess angular momentum in the reaction wheels. During the monthly spacecraft momentum dumping operations, the spacecraft is rotated by about two degrees from the Sun for a day. With SoLEXS FOV for the two detectors are less than 1.8 degrees, the calibration source's spectral lines are clearly visible when the long integration of the spectra is carried out. Figure~\ref{fig:onboardcal} shows an on board calibration source spectra obtained using a long integration to get a good signal-to-noise ratio (SNR). Gaussian fits are carried out for prominent peaks, namely the Mn K-$\alpha$, K-$\beta$ and Ti K-$\alpha$ spectral lines to obtain the fit parameters of gain, offset, and the resolution at 5.9 keV. The fit result for the energy resolution is also marked in the top of Figure~\ref{fig:onboardcal}.

\begin{figure}
    \centering
    \includegraphics[width=1\linewidth]{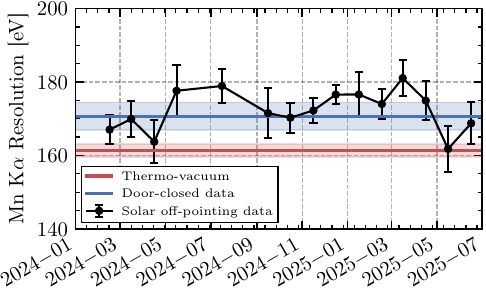}
    \caption{Spectral resolution of Mn K-$\alpha$ over the past one year of observation for SDD2. The uncertainty in measurement of the resolution from thermo-vacuum experiments and door-closed observations are denoted with shaded bands around their respective mean values. It is clear that the spectral resolution is in tact and the variations over the year is within the fitting errors of the spectral lines.}
    \label{fig:resolution_var}
\end{figure}

Since the momentum dumping operations are carried out regularly, it provides an opportunity to study the performance variation of SoLEXS on board at a regular interval. Figure~\ref{fig:resolution_var} shows the spectral resolution variation for SDD2 over one year (between Jan 2024 and July 2025). The mean spectral resolution over this period is $\approx$ 170 eV at 5.9 keV with an error of $\pm$ 10 eV. Note that the spectral resolution obtained during the initial closed door operation duration was also $\approx$ 170 eV at the 5.9 keV \citep{2025JATIS}. The resolution obtained during ground thermo-vacuum as well as during the initial on-board calibration source observation with door closed configuration is also provided in Figure~\ref{fig:resolution_var}, with uncertainty in measurements shown in shaded colour around the respective mean value.

\begin{figure}
    \centering
    \includegraphics[width=1\linewidth]{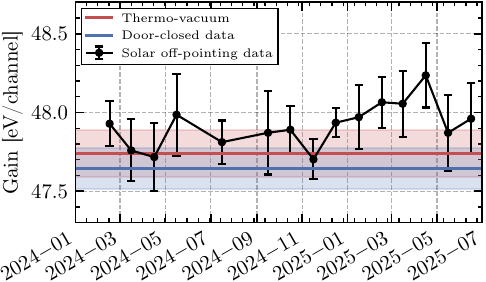}
    \caption{Gain variation of the instrument over time obtained using the on board calibration source. The uncertainty in measurement of the gain from thermo-vacuum experiments and door-closed observations are denoted with shaded bands around their respective mean values.} The gain variation is within 1\% and are within the uncertainties of the measurement itself.
    \label{fig:gain_variation}
\end{figure}

\begin{figure}
    \centering
    \includegraphics[width=1\linewidth]{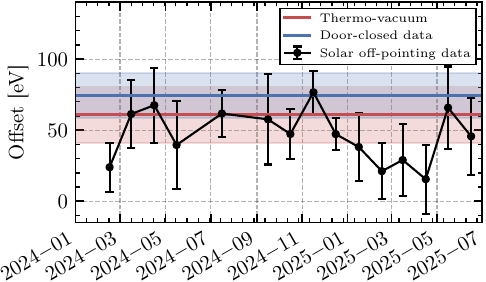}
    \caption{Offset variation of the instrument over time obtained using the on board calibration source. The uncertainty in measurement of the offset from thermo-vacuum experiments and door-closed observations are denoted with shaded bands around their respective mean values. The offset variation is about one channel (of width 47.85 eV, which is mean gain value over the time duration considered here in this work) and are within the uncertainties of the measurement itself.}
    \label{fig:offset_variation}
\end{figure}

While fitting the on board calibration source, apart from the resolution, the gain and offset parameters of the system are also estimated. Variation of the gain and offset is plotted in Figure~\ref{fig:gain_variation} and Figure~\ref{fig:offset_variation}, respectively. The gain variation over the one year period of the data is well within 1\% and that of offset is within one channel width. These variations are seen to be within the uncertainties of the estimation itself. Similar to Figure~\ref{fig:resolution_var}, Figures~\ref{fig:gain_variation} and \ref{fig:offset_variation} includes the gain and offset variation observed during the ground thermo-vacuum test as well as initial on-board calibration observation with door close configuration with the uncertainty in measurement denoted with shaded bands around the respective mean values. From the Figures~\ref{fig:resolution_var}, ~\ref{fig:gain_variation}, and \ref{fig:offset_variation}, it can be concluded that the spectral parameters of the instrument is intact with variations within 1\% for gain and smaller than one channel width for offset. 

\begin{figure}
    \centering
    \includegraphics[width=1\linewidth]{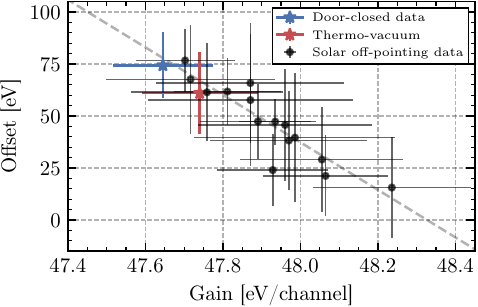}
    \caption{Scatter plot of gain versus offset to understand their relation for on-board data of SoLEXS. It is clear that the gain and offset are closely coupled with a negative correlation. This systematics may be due to calibration lines which are close to each other and hence any small change in the gain will change the offset value. However, the values are closely matches with the thermo-vacuum and door-closed values within the error bars.}
    \label{fig:scatter}
\end{figure}

However, it is also to be pointed out that there are deviations which are systematic for both gain and offset. In order to understand the systematics, scatter plot between the gain and offset was carried out as in Figure~\ref{fig:scatter}. This figure clearly brings out the negative correlation between the gain and offset. Higher the channel width in the system (larger eV/channel), the higher is the offset. This trend may arise from the usage of nearby spectral lines of the calibration source (between 4.5 keV to 6.5keV) compared to the range of spectra SoLEXS measures. Figure~\ref{fig:scatter} also contain the thermo-vacuum as well as door-closed data (acquired during 2021-12-01 to 2023-12-05) values showing that the performance is comparable to that of the on-ground and pre-commissioning phase performance within the error limits of the measurements and very well within the scatter in this figure. However, this trend need to be studied further with more statistical analysis and incorporated in the spectral data fitting to improve on the accuracy.

\section{SoLEXS Observations}

SoLEXS was powered on 16 October 2023 before the L1 insertion of Aditya-L1 carried out on January 06, 2024. During the initial phase of SoLEXS operation, closed door observations, with SoLEXS' bore axis pointed to the Sun, were carried out in order to obtain its on board performance parameters. On 13 December 2023, the one time aperture door mechanism of SoLEXS was operated to expose the detector with the solar light. From then on, SoLEXS is observing the Sun in the soft X-ray energy band until today.

Initial period of SoLEXS operation, called as performance verification (PV) phase, was mostly concentrating on fine tuning its performance using different low energy as well as high energy thresholds to ensure obtaining good soft X-ray spectra with minimal pileup effects. This period was also used to finding the optimum threshold, pileup, and spectral resolution parameters for science phase operation. During this period, SoLEXS spectral range is optimized from 2 to 22 keV. The low energy threshold which was originally planned for 1 keV has to be increased to 2 keV to obtain minimal pileup effects. Currently, SoLEXS does observe down to 1 keV photons with lower efficiency but authors encourage the users to use only from 2 keV and above for spectral analysis. The 1 keV to 2 keV region is being studied for a long term trend to understand the effective area in this band. Once, the effective area correction is optimized in the 1 keV to 2 keV band then this band could also be used with updated calibration parameters.

\begin{figure}
    \centering
    \includegraphics[width=1\linewidth]{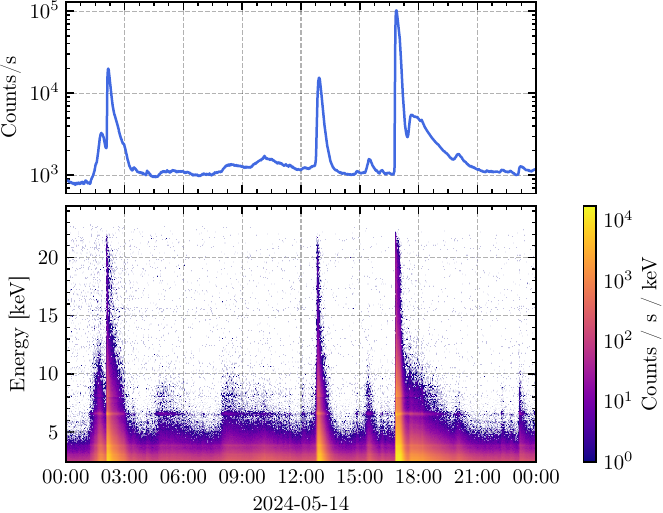}
    \caption{One day light curve from SoLEXS obtained on 14 May 2024 is shown in the top plot. The light curve is added counts in the energy range of 2 to 22 keV. Bottom figure is the 2 dimensional spectrogram of the same with y-axis representing the energy channel and the counts are represented as colours, yellow being the highest count while blue being the lowest.}
    \label{fig:oneday_lc}
\end{figure}

Figure~\ref{fig:oneday_lc} shows one day light curve from SoLEXS with the flux integrated from the 2 to 22 keV band (top plot of figure~\ref{fig:oneday_lc}). The bottom plot shows the spectrogram with the y-axis providing the energy values while that of x-axis is time. The date of observation, 14 May 2025, is also marked in figure~\ref{fig:oneday_lc}. The colour bar represents the counts obtained from SDD2 with yellow being the highest count and blue being the lowest. The color coding is also provided as color bar on the side of figure~\ref{fig:oneday_lc}.

\begin{figure}
    \centering
    \includegraphics[width=1\linewidth]{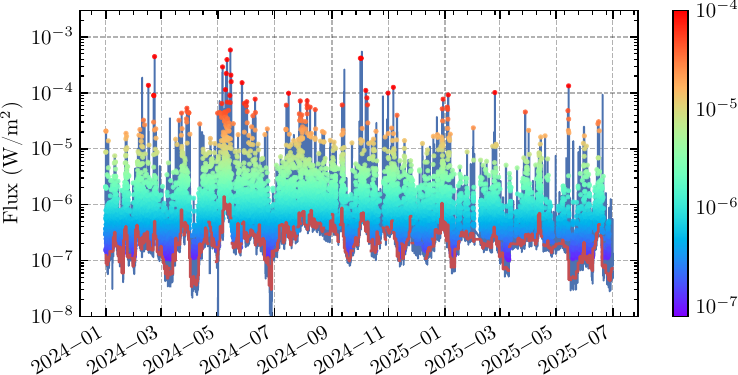}
    \caption{Light curve of SoLEXS for the last 1.5 years of observations in the 2 to 20 keV energy band. Marked in the figure are the flare peaks (as round circles of different colours). Total number of flares observed during the period is 9571 and for different peak energy ranges (in W per m$^{2}$) the number of flares observed are: 10$^{-7}$ to 10$^{-6}$ is 6239, 10$^{-6}$ to 10$^{-5}$ is 3069, 10$^{-5}$ to 10$^{-4}$ is 249, and $>$ 10$^{-4}$ is 14. Note that the GOES flare classification band is different from this band and hence the peak energy is provided rather than the flare class.}
    \label{fig:oneyear_lc}
\end{figure}

Figure~\ref{fig:oneyear_lc} shows the one and half year light curve starting from 01 January 2024 to 30 June 2025. One of the major advantage of SoLEXS is its duty cycle which supersedes all other soft X-ray spectrometers flown so far. Being at L1 and continuously operational, SoLEXS provide the highest duty cycle ($>95\%$) solar observation with continuous data. Solar data from SoLEXS is not available only during the satellite momentum dumping, during satellite orbit correction when the satellite is rotated for thruster firing, and for stellar calibrations. During these periods, SoLEXS data is used for performance check as mentioned in section 2. SoLEXS has seen close to ten thousand flares during its on board operation until end of June 2025.

Figure~\ref{fig:oneyear_lc} also provide the solar coronal background data in the soft X-ray energy band when there are no solar flares. Everyday background is obtained by identifying the lowest flux on that day and this analysis is carried out for the whole one and half year duration. The red line in Figure~\ref{fig:oneyear_lc} shows the background during this period. As the soft X-ray flux of Sun do vary depending on its quiet period magnetic activities, the red mark traces the magnetic activities of Sun during these observations. Note that the quiet period magnetic activities refers to the magnetic activities present on the Sun when there are no flares observed (or effectively non-flaring period). The highest non-flaring background flux observed was during the month of May 2024 when the big geo-effective storm was produced due to multiple X-class flares on the Sun along with multiple CMEs.

\section{Solar Flare Observations with SoLEXS}

Solar flares are sudden eruption of non-potential energy, stored inside a magnetic configuration before the eruption which manifest itself as an increase in the brightness of the localised regions on the Sun, especially closer to strong magnetic field regions like sunspots and in X-ray band \citep{2017LRSP...14....2B}. They are well studied using the soft X-ray spectrometer instruments by earlier missions like RHESSI \citep{2022hxga.book...63D}, X-ray solar monitor (XSM) on chandrayaan-2 (\citeauthor{2024SoPh..299....8V}, \citeyear{2024SoPh..299....8V}; \citeauthor{2023ApJ...959L..29K}, \citeyear{2024SoPh..299....8V}; \citeauthor{2023ApJ...955..146M}, \citeyear{2023ApJ...955..146M}; \citeauthor{2023SoPh..298...55N}, \citeyear{2023SoPh..298...55N}), and Spectrometer telescope for imaging X-rays (STIX) on solar orbiter (\citeauthor{2024A&A...692A.176C}, \citeyear{2024A&A...692A.176C}; \citeauthor{2024AGUFMSH22B..05C}, \citeyear{2024AGUFMSH22B..05C}).

\begin{figure}
    \centering
    \includegraphics[width=1\linewidth]{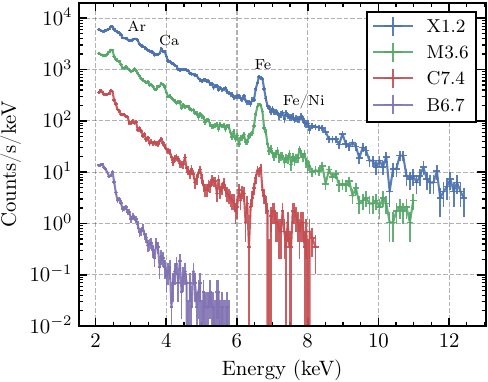}
    \caption{Observed SoLEXS spectra for different GOES class of flares to indicate the signal to noise ratio obtained for different energy. Note that the spectra is for one second at the peak of the flare.}
    \label{fig:SoLEXS_spectra_flareclass}
\end{figure}

Over the last one and half years observations, close to ten thousand flares are recorded by SoLEXS instrument. Figure~\ref{fig:oneyear_lc} shows the light curve observed during this period in the 2 to 22 keV energy band. Points with different colours mark the peak of the solar flares of different energies in the 2 to 22 keV soft X-ray band. Each of these flares' soft X-ray spectra is also observed by SoLEXS. Few sample spectra observed during the peak of the solar flares of different GOES class is shown in figure~\ref{fig:SoLEXS_spectra_flareclass} from SDD2. As the flare class increases, SoLEXS by virtue of its sensitivity at higher energies, is able to accurately capture the solar spectrum in wide energy range. The emission lines from the highly ionized `Fe' line originating at the high temperature plasma is easily observed down to `C' class flares. The sensitivity for `B' class flare with SDD2 is poorer due to its small aperture.

Apart from the `Fe' line at 6.7 keV which is prominent in all flares, there are `Fe-Ni' complex around 8 keV, `Ar' and `Ca' lines (marked in Figure~\ref{fig:SoLEXS_spectra_flareclass}) can also be seen in the spectra. Owing to the rich spectra observed by SoLEXS one can perform flare plasma diagnostics with its data. In order to derive the plasma parameters, forward model fitting is used. The spectra obtained by SoLEXS are fitted with isothermal plasma model after including the spectral and area response function, SRF and ARF respectively \citep{2026SoPh..301...96S, 2025JATIS}.

\begin{figure}
    \centering
    \includegraphics[width=1\linewidth]{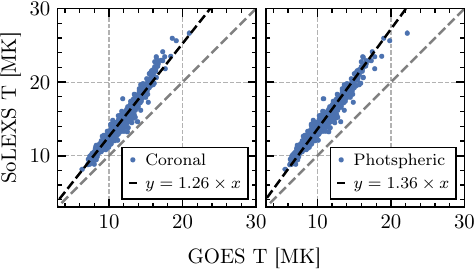}
    \caption{SoLEXS and GOES coronal temperature comparison. The temperature estimates from SoLEXS uses photospheric and coronal abundance for the left and right plot, respectively. For GOES, it is their standard two band ratio method. Note that SoLEXS always provide higher temperature than GOES due to its spectroscopic nature compared to GOES' two band temperature estimate.}
    \label{fig:GOES-SoLEXS-Temp_peakflare_both}
\end{figure}

Using the method discussed in section 5 of \citeauthor{2026SoPh..301...96S}, \citeyear{2026SoPh..301...96S}, the coronal physical parameters like temperature, emission measure, and abundances in the coronal plasma were derived.
The isothermal approximation is used to fit the observed spectra to derive the appropriate physical parameters mentioned above. Figure~\ref{fig:GOES-SoLEXS-Temp_peakflare_both} shows a comparison of the derived temperature to that derived from the GOES 16 data using photospheric abundance values. The left and right plot of Figure~\ref{fig:GOES-SoLEXS-Temp_peakflare_both} is similar except that the coronal abundances are used in the left plot compared to the photospheric abundances used in the right plot.

As expected, SoLEXS provides higher temperature than GOES due to its superior spectral resolution. For example, temperature estimated from RHESSI and GOES were compared in \cite{McTiernan2009}  and estimated that the temperature derived using RHESSI spectra is about 1.12 times that of temperature derived using GOES data using the standard two band ratio method (refer Figure 4 of \cite{McTiernan2009}). Figure~\ref{fig:GOES-SoLEXS-Temp_peakflare_both} also shows that the increase in temperature with respect to GOES is much higher in the hotter plasma (for temperatures above $\approx$ 14MK).

\begin{figure}
    \centering
    \includegraphics[width=1\linewidth]{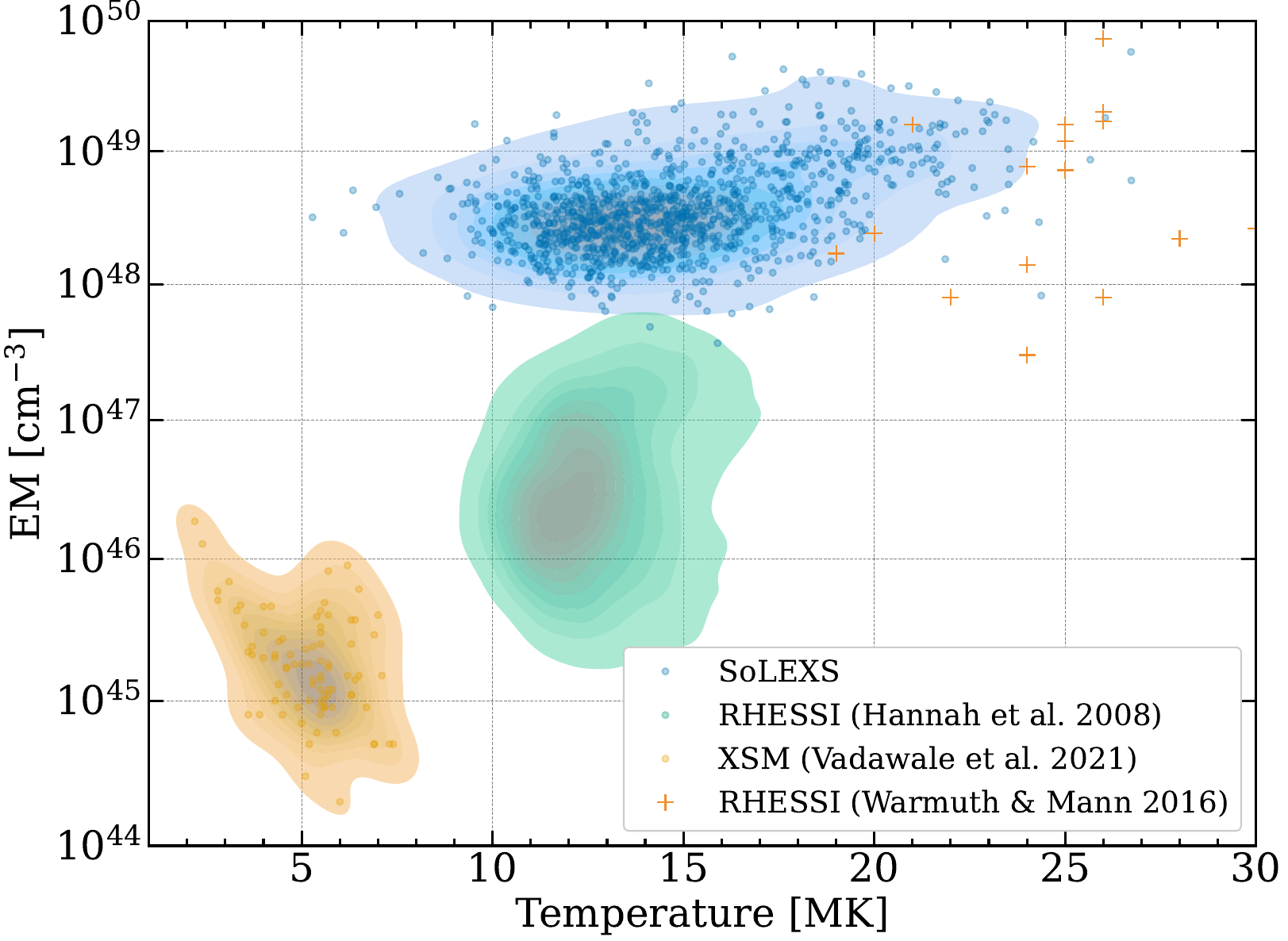}
    \caption{Temperature and emission measure comparison from observations using different instruments at different epochs. Note that XSM observations \citep{Vadawale2021} were during the quiet solar period while that for SoLEXS is during the solar maximum. Coronal temperature difference obtained from these two epochs clearly mentions the same. RHESSI data contains both quiet \citep{2008ApJ...677..704H} as well as solar maximum period \citep{Warmuth2016}.}
    \label{fig:em-temp-comparison}
\end{figure}

Figure~\ref{fig:em-temp-comparison} shows a comparison of the temperature and emission measure obtained from SoLEXS along with other instruments like XSM and RHESSI. Note that the XSM data (marked as yellow) used for this comparison was obtained during the solar minimum phase and hence shows lower temperature and emission measures. Also, XSM uses multi-temperature plasma model. RHESSI (marked as green) shows temperatures similar to that of SoLEXS but lower emission measure. RHESSI data contains both solar minimum as well as maximum duration while SoLEXS is only during solar maximum period. 
 
The discrepancy in emission measures between SoLEXS and RHESSI arises from a combination of instrumental and methodological factors. Specifically, the instruments possess different spectral resolutions. SoLEXS has a resolution of approximately 170 eV, whereas RHESSI's resolution is roughly 1 keV. This difference alters how line emissions are decoupled from the continuum during spectral fitting. Furthermore, the modeling strategies differ fundamentally between the two studies. The RHESSI parameters derived by \citet{2008ApJ...677..704H} relied on a fixed-abundance thermal plus non-thermal model, utilizing an iterative fitting technique across different energy ranges. In contrast, the SoLEXS data is evaluated using a variable abundances thermal model. These variations in spectral resolution, assumed abundances, and fitting energy ranges introduce systematic offsets in the derivation of temperature and emission measure.

\begin{figure}
    \centering
    \includegraphics[width=0.9\linewidth]{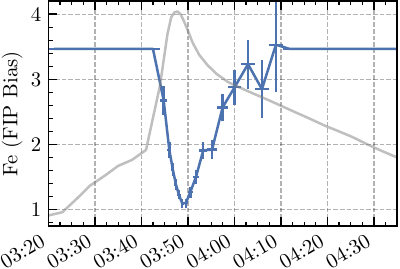}
    \caption{Fe abundance (FIP bias) variation with time during a flare observed with SoLEXS. 
    The blue points represent the derived Fe abundance, and the grey line shows the SoLEXS light curve to track the flare's evolution.
    It is clear from this figure that the Fe abundance reaches to close to the photospheric values during the peak of the flare while during non flaring time it is enhanced compared to its photospheric values.}
    \label{fig:Fe_abundance_flare}
\end{figure}

Figure~\ref{fig:Fe_abundance_flare} shows the `Fe' abundance variation as a function of flare evolution. During the pre flare phase, the solar coronal abundances of elements like `Fe' (known as low first ionization potential - FIP, element) show higher values compared to the photospheric values (called as FIP bias). Interested reader may refer to \cite{2015LRSP...12....2L} for details about the FIP and inverse FIP in solar atmosphere. It is previously observed \citep{2014SoPh..289.1585N, 2020SoPh..295..175N, 2021ApJ...909...17L, 2021ApJ...920....4M, 2023SoPh..298...55N} that the FIP bias decreases during the flare evolution and reaches as close to the photospheric values at the flare peak. SoLEXS observation of the flares also show the variation of the elemental abundances during the flares as seen in Figure~\ref{fig:Fe_abundance_flare}. As reported earlier, during solar flares, the abundances of low FIP elements reaches to the photospheric value compared to non-flaring time.  Figure~\ref{fig:Fe_abundance_flare} clearly brings out this trend for the low FIP element of `Fe'. The blue line and data points is the measured FIP bias (enhancement with respect to Photospheric values) during a flare. The flare light curve is shown as grey line. It can be seen that the 'Fe' abundances reaches to the photospheric value (bias equal to 1) and return back to coronal values after the flare peak.

\subsection{Coronal Heating Studies with SoLEXS}

Although the solar corona has been observed and studied in
detail for a long time, the high temperature of the corona has not yet been fully understood \citep{2017PJAB...93...87S}. It is
observed that weaker flare occurs more often than larger 
flares \citep{1991SoPh..133..357H} 
and hence weaker flares are possible candidates for the high temperature of solar corona especially during the quiet Sun period. 
For sufficient coronal heating, the index in the power-law relation between the
flare occurrence and its energy has to be about -2.0 
\citep{2004psci.book.....A}. The derived power-law index varies from -1.4 to
-2.8 obtained with different instruments of varying spectral and spatial
resolution \citep{2004psci.book.....A}.

\cite{2008ApJ...677..704H, 2011SSRv..159..263H} and \cite{2008ApJ...677.1385C} discuss the implication of fitting a power law to the RHESSI data due to two reasons: (i) turnover at lower energies and (ii) steeper cut-off at higher energies. Figure 2.1 in \cite{2011SSRv..159..263H} shows a typical frequency distribution of flare thermal energy from different observations. RHESSI data, which are the only high spectral resolution data in this figure (and were available during that time), clearly show the two effects above. The reason for (i) is missing of smaller events due to insufficient counts to find and successfully analyse them whereas for (ii) it is due to the attenuating shutter which increases the low-energy cut-off. It should also be noted that these turnovers can also occur due to a basic physical mechanism even if the instrument is infinitely sensitive (\cite{2017PJAB...93...87S}; also refer to Figure 10 in \cite{2017PJAB...93...87S}).

Although, RHESSI has allowed the study of thermal and non-thermal energy contents in micro-flares systematically \citep{2008ApJ...677..704H}, the uncertainty remains in separating the thermal from non-thermal 
due to instrumental effects and biases. In order to overcome
these limitations, an instrument with better energy resolution
and lower background is necessary to unambiguously study the 
energy contents of micro-flares. Such instruments are already 
flown (XSM on Chandrayaan-1 and - 2 around Moon -
\cite{2014AdSpR..54.2021V}, \cite{2008NIMPA.596..317A}, 
\cite{2002P&SS...50.1345H}; Miniature X-ray Solar Spectrometer (MinXSS) series from low-earth orbit 
- \cite{2018SoPh..293...21M}). SoLEXS will be one such similar instrument to that of the above but its location advantage provides 100\% duty cycle 
compared to the above mentioned X-ray instruments. Also, 
SoLEXS sensitivity will be an order more than XSM on Chandrayaan-2 
especially during quiet solar conditions due to its larger aperture size.

Recently, 
\cite{2024SoPh..299....8V} have studied all flares from XSM on board Chandrayaan-2 and derived the power law to be close to two (1.96), 
indicating that nanoflares do play a significant role in 
coronal heating (Figure 10 in \cite{2024SoPh..299....8V}). \cite{2022ApJ...940L..38U} studied nanoflare heating in solar corona using X-ray observations from XSM on board Chandrayaan-2. They derived typical impulsive event frequencies, timescales, amplitudes, and the distribution of
amplitudes for nanoflares.
A very recent study by \cite{2025ApJ...980..209A} shows that majority of astrophysical cases follow the fractal-diffusive self-organized criticality (FD-SOC) model for the frequency distribution of fluxes and fluences with a power-law distribution of 1.8 for flux and 1.67 for fluences.
\cite{2025arXiv250318136A} find that such SOC model works for stellar flares also covering almost 13-orders of magnitude.

\begin{figure}
    \centering
    \includegraphics[width=1\linewidth]{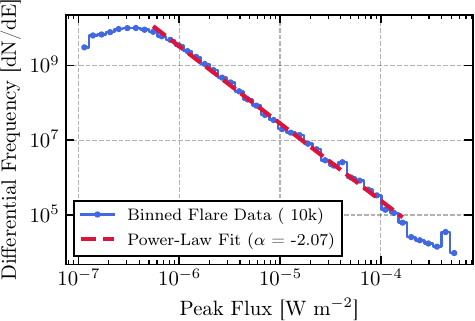}
    \caption{Flare frequency distribution of Solar flares observed with SoLEXS over one plus year time period. About ten thousand flares are used to obtain this distribution. 
    }
    \label{fig:flare_freq}
\end{figure}

\begin{figure}
    \centering
    \includegraphics[width=1\linewidth]{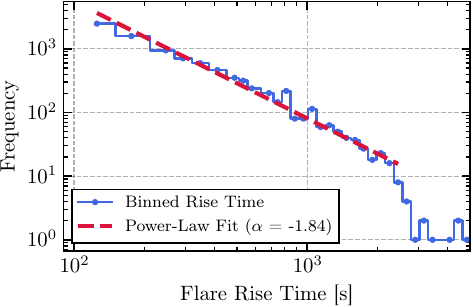}
    \caption{Solar flare rise time distribution of the flares observed with SoLEXS. The rise time indicates the energy injection rate in the flares. The distribution shows that large number of flares have shorter rise time.}
    \label{fig:risetime}
\end{figure}

The flare frequency studies are also carried out with close to ten thousand flares observed by SoLEXS during the last one plus year of science operation phase. Both the flare frequency and rise time distribution analysis are carried out and shown in the figure~\ref{fig:flare_freq} and figure~\ref{fig:risetime}, respectively.

The power law for the flare frequency is {$\mathbf{-2.07} \pm \mathbf{0.02}$} which indicates the coronal heating by the small scale reconnection (micro- and nano-flares) and close to the values obtained in earlier studies (\cite{2024SoPh..299....8V} and references in it). 

The observed turnover at low flux values is consistent with the findings of \citet{Aschwanden2012}, who noted a gradual deviation from the power-law distribution near the instrument's detection threshold.

Figure~\ref{fig:risetime} shows the rise time distribution of solar flares observed by SoLEXS. It clearly indicates that there are more flares with rise time shorter and hence more impulsive flares during the solar maximum period observations. 
 
The steeper fall-off in the distribution for rise times longer than 2000 seconds is a statistical artifact due to a limited number of samples in this regime.

The power-law fit for the rise time is {$\mathbf{-1.84} \pm \mathbf{0.07}$} closely matching with FD-SOC model.

\section{Ambient Solar Coronal Plasma}

During the year of 2024 and first of half of 2025, the Sun was at its maximum. Many large solar flare events manifested during May 2024 and October 2024. A large number of X-class flares are also seen during this period of solar cycle 25. In between these dynamic events, SoLEXS also observed the quiet non-flaring corona during the current solar maximum. The background seen during this period is also marked in Figure~\ref{fig:oneyear_lc} as red colour line. To understand the coronal plasma conditions during this period, spectra from SoLEXS during this period are analysed for plasma temperature and emission measure.
The one-second spectra corresponding to the times when the solar flux is lower than a threshold flux are binned to generate solar background spectra for each day. The daily solar background X-ray spectra were modelled using the CHIANTI isothermal plasma model implemented in chspec package (https://github.com/xastprl/chspec) in XSPEC (\cite{1999asclsoft10005A}). This model describes emission from an optically thin, collisionally ionized plasma in thermal equilibrium at a single temperature. The emitted spectrum includes both continuum (free–free and free–bound) and line emission, computed using the CHIANTI atomic database, which is specifically optimized for solar and coronal plasmas (CHIANTI abundance dataset: ($"sun\_coronal\_feldman\_1992\_ext.abund"$). The solar X-ray background spectra were fit to estimate the coronal temperature and emission measure while keeping the abundances fixed at coronal (default) value.

\begin{figure}
    \centering
    \includegraphics[width=1\linewidth]{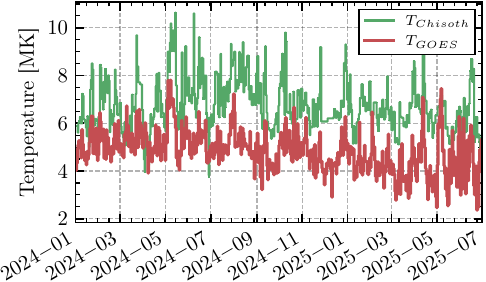}
    \caption{Solar coronal temperature over the past one year obtained from SoLEXS in comparison with the same parameter from GOES.}
    \label{fig:temp_oneyear}
\end{figure}

\begin{figure}
    \centering
    \includegraphics[width=1\linewidth]{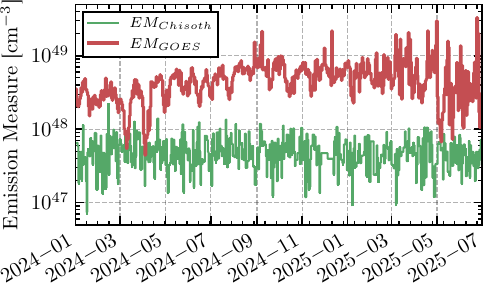}
    \caption{Solar coronal emission measure over the past one year obtained from SoLEXS in comparison with the same parameter from GOES.}
    \label{fig:EM-oneyear}
\end{figure}

Figure~\ref{fig:temp_oneyear} shows the variation of temperature during this period using two different models as mentioned in the figure. The temperature derived from GOES daily background flux using two-band ratio data is also shown in this figure for comparison. In all cases, the model assumed is a simplistic isothermal model. The GOES spectral response curve shows a peak at lower energies that are more sensitive to lower temperatures than higher temperatures. Hence, it is likely to underestimate the coronal temperature than that derived from spectral analysis, which more accurately captures the spectral shape that is mainly dictated by the coronal temperature, and hence accurately estimates the temperature. The derived temperature for GOES is much smoother than that from SoLEXS due to its higher SNR (being band averaged), while that of SoLEXS is derived using spectral fitting where each spectral channel has lower signal due to redistribution of photons into the defined energy bins. Figure~\ref{fig:EM-oneyear} shows the lower emission measure as expected from SoLEXS. Again the smoothness shown in GOES is due to its larger SNR because of band averaging.

\section{Large Aperture Observations}

As detailed in \cite{2025SoPh..300...87S, 2025JATIS}, SoLEXS has two SDD detectors to cover the large dynamic range of solar flares. While SDD2 provides the science data, SDD1 is often saturated due to large area (about 67 times bigger in area) and hence high count rate. While the high count rate in SDD1 will affect the spectral performance, its light curve provides high sensitivity in soft X-ray emission from the Sun.

\begin{figure}
    \centering
    \includegraphics[width=1\linewidth]{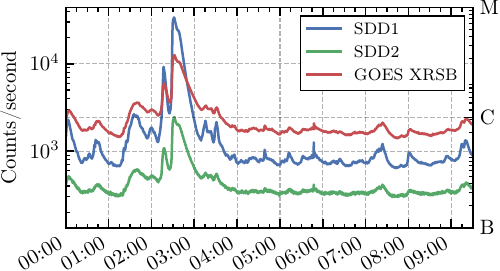}
    \caption{Large aperture (SDD1) observations in comparison to small aperture (SDD2) and GOES in the same energy band.}
    \label{fig:large-vs-small}
\end{figure}

Figure~\ref{fig:large-vs-small} shows an example light curve from SDD1 in comparison with SDD2 and GOES. Data is obtained on 7 August 2025. Note that the unit of SoLEXS is in counts per second while that of GOES is in flux unit. The conversion from counts to flux for SDD1 is yet to be carried out including pile up corrections. The light curve readily reveals the higher sensitivity of SDD1 compared to SDD2. Small increase in flux as seen by SDD1 is visible much better than that of SDD2 indicating the improved sensitivities purely due to the larger area.

\begin{figure}
    \centering
    \includegraphics[width=1\linewidth]{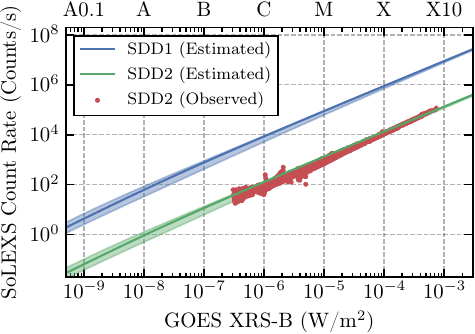}
    \caption{Expected counts to the observed counts for SDD2 and the projected expected count for SDD1.}
    \label{fig:SDD1-SDD2-comparison}
\end{figure}

Figure~\ref{fig:SDD1-SDD2-comparison} brings out the expected flux for the two detectors of SoLEXS. The ratio of these two expected flux is around 67. For SDD2, the observed flux is also plotted which matches quiet well with that of expected. This plot also provides a comparison with that of GOES instrument and also the conversion from counts to flux unit for SoLEXS. Given the higher sensitivity of larger aperture detector, it is anticipated that spectral studies of lower class flares during the solar minimum can be studied better with this detector. 

\section{Summary}

The Solar Low Energy X-ray Spectrometer (SoLEXS) has been in operation from 16 October 2023 when the first power on was carried out. SoLEXS has two detectors, with an effective area ratio of 1:67, to cover the large dynamic range of solar flares. Though both detectors are in operation, the spectra from the small aperture detector are utilized for science purposes. The data from the larger aperture would be useful during solar minimum, where the SNR of observations from smaller aperture would be insufficient for spectral analysis. However, the light curves are useful for any variability studies.

The performance of SoLEXS instrument over the last one and half years remain stable and provides soft X-ray spectra of the solar corona for every second. The large duty cycle ($>$ 95\%) of the instrument, due to the unique vantage point of Aditya-L1, allowed SoLEXS to observe close to ten thousand flares during this period. These observations include the largest geo-magnetic storm during the May 2024 events which had many X-class flares followed by multiple CMEs.

The consistent soft X-ray spectra from SoLEXS allows to study the plasma parameters and its dynamics during solar flares as well as during quiet period. The derived temperature and emission measures are consistent with previous observations from RHESSI and GOES. The abundance variations during solar flares are also shown to be in agreement with previous observations from other similar experiments. The flare frequency and rise time distribution results are as anticipated from earlier understanding of solar flares. The quiet solar plasma parameter variations in the current solar maxima is also derived from SoLEXS. Coronal temperature during the quiet period during the last one and half year is between 6 MK to 8 MK. While these science results confirm the earlier understanding, there are few new results which are being studied. One such study can be seen in \cite{2026SoPh..301...96S}.

The light curves from SDD1, SDD2, and GOES match well after taking into account the difference in their effective area. The higher sensitivity of SDD1 is clearly visible in the light curve comparison between SDD2 and GOES.

\bibliography{solexs_oneyear_bibliography}{}

\begin{thebibliography}{}
\expandafter\ifx\csname natexlab\endcsname\relax\def\natexlab#1{#1}\fi

\bibitem[{{Alha} {$et~al$.}(2008){Alha}, {Huovelin}, {Hackman}, {Andersson},
  {Howe}, {Esko}, \& {V{\"a}{\"a}n{\"a}nen}}]{2008NIMPA.596..317A}
{Alha}, L., {Huovelin}, J., {Hackman}, T., {$et~al$.} 2008, Nuclear Instruments
  and Methods in Physics Research A, 596, 317

\bibitem[{{Arnaud} {$et~al$.}(1999){Arnaud}, {Dorman}, \&
  {Gordon}}]{1999asclsoft10005A}
{Arnaud}, K., {Dorman}, B., \& {Gordon}, C. 1999, {XSPEC: An X-ray spectral
  fitting package}, Astrophysics Source Code Library, record ascl:9910.005,
  ascl:9910.005

\bibitem[{{Aschwanden}(2004)}]{2004psci.book.....A}
{Aschwanden}, M.~J. 2004, {Physics of the Solar Corona. An Introduction}
  (Praxis Publishing Ltd., Chichester, UK, and Springer-Verlag Berlin)

\bibitem[{{Aschwanden}(2025)}]{2025ApJ...980..209A}
---. 2025, \apj, 980, 209

\bibitem[{{Aschwanden} {$et~al$.}(2025){Aschwanden}, {Carolus}, \&
  {Schrijver}}]{2025arXiv250318136A}
{Aschwanden}, M.~J., {Carolus}, \& {Schrijver}, J. 2025, arXiv e-prints,
  arXiv:2503.18136

\bibitem[{Aschwanden \& Freeland(2012)}]{Aschwanden2012}
Aschwanden, M.~J., \& Freeland, S.~L. 2012, \apj, 754, 112

\bibitem[{{Benz}(2017)}]{2017LRSP...14....2B}
{Benz}, A.~O. 2017, Living Reviews in Solar Physics, 14, 2

\bibitem[{{Christe} {$et~al$.}(2008){Christe}, {Hannah}, {Krucker},
  {McTiernan}, \& {Lin}}]{2008ApJ...677.1385C}
{Christe}, S., {Hannah}, I.~G., {Krucker}, S., {McTiernan}, J., \& {Lin}, R.~P.
  2008, \apj, 677, 1385

\bibitem[{{Collier} {$et~al$.}(2024{\natexlab{a}}){Collier}, {Krucker},
  {Hayes}, {Ryan}, {Berghmans}, \& {Kraaikamp}}]{2024AGUFMSH22B..05C}
{Collier}, H., {Krucker}, S., {Hayes}, L., {$et~al$.} 2024{\natexlab{a}}, in
  AGU Fall Meeting Abstracts, Vol. 2024, AGU Fall Meeting Abstracts, SH22B--05

\bibitem[{{Collier} {$et~al$.}(2024{\natexlab{b}}){Collier}, {Hayes},
  {Purkhart}, {Krucker}, {Ryan}, {Polito}, {Veronig}, {Harra}, {Berghmans},
  {Kraaikamp}, {Dominique}, {Dolla}, \& {Verbeeck}}]{2024A&A...692A.176C}
{Collier}, H., {Hayes}, L.~A., {Purkhart}, S., {$et~al$.} 2024{\natexlab{b}},
  \aap, 692, A176

\bibitem[{{Dennis} {$et~al$.}(2022){Dennis}, {Shih}, {Hurford}, \&
  {Saint-Hilaire}}]{2022hxga.book...63D}
{Dennis}, B., {Shih}, A.~Y., {Hurford}, G.~J., \& {Saint-Hilaire}, P. 2022, in
  Handbook of X-ray and Gamma-ray Astrophysics, ed. C.~{Bambi} \&
  A.~{Sangangelo} (Springer), 63

\bibitem[{{Hannah} {$et~al$.}(2008){Hannah}, {Christe}, {Krucker}, {Hurford},
  {Hudson}, \& {Lin}}]{2008ApJ...677..704H}
{Hannah}, I.~G., {Christe}, S., {Krucker}, S., {$et~al$.} 2008, \apj, 677, 704

\bibitem[{{Hannah} {$et~al$.}(2011){Hannah}, {Hudson}, {Battaglia}, {Christe},
  {Ka{\v{s}}parov{\'a}}, {Krucker}, {Kundu}, \&
  {Veronig}}]{2011SSRv..159..263H}
{Hannah}, I.~G., {Hudson}, H.~S., {Battaglia}, M., {$et~al$.} 2011, \ssr, 159,
  263

\bibitem[{{Hudson}(1991)}]{1991SoPh..133..357H}
{Hudson}, H.~S. 1991, \solphys, 133, 357

\bibitem[{{Huovelin} {$et~al$.}(2002){Huovelin}, {Alha}, {Andersson},
  {Andersson}, {Browning}, {Drummond}, {Foing}, {Grande},
  {H{\"a}m{\"a}l{\"a}inen}, {Laukkanen}, {L{\"a}ms{\"a}}, {Muinonen}, {Murray},
  {Nenonen}, {Salminen}, {Sipil{\"a}}, {Taylor}, {Vilhu}, {Waltham}, \&
  {Lopez-Jorkama}}]{2002P&SS...50.1345H}
{Huovelin}, J., {Alha}, L., {Andersson}, H., {$et~al$.} 2002, \planss, 50, 1345

\bibitem[{{Kepa} {$et~al$.}(2023){Kepa}, {Siarkowski}, {Awasthi}, {Sylwester},
  \& {Sylwester}}]{2023ApJ...959L..29K}
{Kepa}, A., {Siarkowski}, M., {Awasthi}, A.~K., {Sylwester}, J., \&
  {Sylwester}, B. 2023, \apjl, 959, L29

\bibitem[{{Laming}(2015)}]{2015LRSP...12....2L}
{Laming}, J.~M. 2015, Living Reviews in Solar Physics, 12, 2

\bibitem[{{Laming}(2021)}]{2021ApJ...909...17L}
---. 2021, \apj, 909, 17

\bibitem[{{Lin} {$et~al$.}(2002){Lin}, {Dennis}, {Hurford}, {Smith}, {Zehnder},
  {Harvey}, {Curtis}, {Pankow}, {Turin}, {Bester}, {Csillaghy}, {Lewis},
  {Madden}, {van Beek}, {Appleby}, {Raudorf}, {McTiernan}, {Ramaty}, {Schmahl},
  {Schwartz}, {Krucker}, {Abiad}, {Quinn}, {Berg}, {Hashii}, {Sterling},
  {Jackson}, {Pratt}, {Campbell}, {Malone}, {Landis}, {Barrington-Leigh},
  {Slassi-Sennou}, {Cork}, {Clark}, {Amato}, {Orwig}, {Boyle}, {Banks},
  {Shirey}, {Tolbert}, {Zarro}, {Snow}, {Thomsen}, {Henneck}, {Mchedlishvili},
  {Ming}, {Fivian}, {Jordan}, {Wanner}, {Crubb}, {Preble}, {Matranga}, {Benz},
  {Hudson}, {Canfield}, {Holman}, {Crannell}, {Kosugi}, {Emslie}, {Vilmer},
  {Brown}, {Johns-Krull}, {Aschwanden}, {Metcalf}, \&
  {Conway}}]{2002SoPh..210....3L}
{Lin}, R.~P., {Dennis}, B.~R., {Hurford}, G.~J., {$et~al$.} 2002, \solphys,
  210, 3

\bibitem[{McTiernan(2009)}]{McTiernan2009}
McTiernan, J.~M. 2009, \apj, 697, 94–99

\bibitem[{{Mondal} {$et~al$.}(2023){Mondal}, {Vadawale}, {Del Zanna}, {Mithun},
  {Sarkar}, {Mason}, {Janardhan}, \& {Bhardwaj}}]{2023ApJ...955..146M}
{Mondal}, B., {Vadawale}, S.~V., {Del Zanna}, G., {$et~al$.} 2023, \apj, 955,
  146

\bibitem[{{Mondal} {$et~al$.}(2021){Mondal}, {Sarkar}, {Vadawale}, {Mithun},
  {Janardhan}, {Del Zanna}, {Mason}, {Mitra-Kraev}, \&
  {Narendranath}}]{2021ApJ...920....4M}
{Mondal}, B., {Sarkar}, A., {Vadawale}, S.~V., {$et~al$.} 2021, \apj, 920, 4

\bibitem[{{Moore} {$et~al$.}(2018){Moore}, {Caspi}, {Woods}, {Chamberlin},
  {Dennis}, {Jones}, {Mason}, {Schwartz}, \& {Tolbert}}]{2018SoPh..293...21M}
{Moore}, C.~S., {Caspi}, A., {Woods}, T.~N., {$et~al$.} 2018, \solphys, 293, 21

\bibitem[{{Nama} {$et~al$.}(2023){Nama}, {Mondal}, {Narendranath}, \&
  {Paul}}]{2023SoPh..298...55N}
{Nama}, L., {Mondal}, B., {Narendranath}, S., \& {Paul}, K.~T. 2023, \solphys,
  298, 55

\bibitem[{{Narendranath} {$et~al$.}(2014){Narendranath}, {Sreekumar}, {Alha},
  {Sankarasubramanian}, {Huovelin}, \& {Athiray}}]{2014SoPh..289.1585N}
{Narendranath}, S., {Sreekumar}, P., {Alha}, L., {$et~al$.} 2014, \solphys,
  289, 1585

\bibitem[{{Narendranath} {$et~al$.}(2020){Narendranath}, {Sreekumar}, {Pillai},
  {Panini}, {Sankarasubramanian}, \& {Huovelin}}]{2020SoPh..295..175N}
{Narendranath}, S., {Sreekumar}, P., {Pillai}, N.~S., {$et~al$.} 2020,
  \solphys, 295, 175

\bibitem[{Parker(1988)}]{Parker1988}
Parker, E.~N. 1988, \apj, 330, 474

\bibitem[{{Sakurai}(2017)}]{2017PJAB...93...87S}
{Sakurai}, T. 2017, Proceedings of the Japan Academy, Series B, 93, 87

\bibitem[{{Sankarasubramanian} {$et~al$.}(2025){Sankarasubramanian}, {Bug},
  {Sarwade}, {Sharan}, {Kumar}, {Kushwaha}, {Verma}, {Ramadevi},
  {Lakshmipathaiah}, {Thakur}, {Gupta}, {Sharma}, {Justin}, {Narendra},
  {Adoni}, {Srikanth}, {Subramanian}, {Sahu}, {Pai}, {Mustafa}, {Parate},
  {Shamrao}, {Dey}, {T}, {Upadhyay}, {T}, {Malhotra}, {Satyanarayana},
  {Thejasree}, {S}, {G S}, {Patra}, {Maiya}, {A}, {A}, {Shivam}, \&
  {Purohit}}]{2025SoPh..300...87S}
{Sankarasubramanian}, K., {Bug}, M., {Sarwade}, A., {$et~al$.} 2025, \solphys,
  300, 87

\bibitem[{Sarwade {$et~al$.}(2025a)Sarwade, Kushwaha, Ramadevi, Bug,
  Lakshmipathaiah, Verma, Sharan, \& Sankarasubramanian}]{2025JATIS}
Sarwade, A.~R., Kushwaha, A., Ramadevi, M.~C., {$et~al$.} 2025a, Journal of
  Astronomical Telescopes, Instruments, and Systems, 11, 045005

\bibitem[{{Sarwade} {$et~al$.}(2026){Sarwade}, {Sankarasubramanian}, {Bug},
  {Sharan}, {Lakshmipathaiah}, {Kushwaha}, {Ramadevi}, \&
  {Verma}}]{2026SoPh..301...96S}
{Sarwade}, A.~R., {Sankarasubramanian}, K., {Bug}, M., {$et~al$.} 2026,
  \solphys, 301, 96

\bibitem[{Shanmugam {$et~al$.}(2015)Shanmugam, Acharya, Vadawale, \&
  Mazumdar}]{Shanmugam2015}
Shanmugam, M., Acharya, Y., Vadawale, S., \& Mazumdar, H. 2015, Journal of
  Instrumentation, 10, P09005–P09005

\bibitem[{{Smith} {$et~al$.}(2002){Smith}, {Lin}, {Turin}, {Curtis},
  {Primbsch}, {Campbell}, {Abiad}, {Schroeder}, {Cork}, {Hull}, {Landis},
  {Madden}, {Malone}, {Pehl}, {Raudorf}, {Sangsingkeow}, {Boyle}, {Banks},
  {Shirey}, \& {Schwartz}}]{2002SoPh..210...33S}
{Smith}, D.~M., {Lin}, R.~P., {Turin}, P., {$et~al$.} 2002, \solphys, 210, 33

\bibitem[{{Tripathi} {$et~al$.}(2025){Tripathi}, {Ramaprakash},
  {Padinhatteeri}, {Sarkar}, {Burse}, {Tyagi}, {Kesharwani}, {Sinha}, {Joshi},
  {Deogaonkar}, {Roy}, {Nived}, {Gopalakrishnan}, {Kulkarni}, {Khan}, {Ghosh},
  {Rajarshi}, {Modi}, {Kumar}, {Yadav}, {Varma}, {Bayanna}, {Chordia},
  {Karmakar}, {Abraham}, {Adithya}, {Adoni}, {Ahmed}, {Banerjee}, {Bhargava
  Ram}, {Bhandare}, {Chatterjee}, {Chillal}, {Dey}, {Gandorfer}, {Gowda},
  {Haridas}, {Jain}, {James}, {Jayakumar}, {Justin}, {Nagaraju}, {Kathait},
  {Khodade}, {Kiran}, {Kohok}, {Krivova}, {Kumar}, {Mehandiratta}, {Mestry},
  {Motamarri}, {Mustafa}, {Nandy}, {Narendra}, {Navle}, {Parate}, {Pillai},
  {Punnadi}, {Rajendra}, {Ravi}, {Raha}, {Sankarasubramanian}, {Sarvar},
  {Shaji}, {Sharma}, {Singh}, {Singh}, {Solanki}, {Subramanian}, {T}, {T},
  {Thatimattala}, {Tota}, {Vishnu}, {Unnikrishnan}, {Vadodariya}, {Veeresha},
  \& {Venkateswaran}}]{Tripathi2025}
{Tripathi}, D., {Ramaprakash}, A.~N., {Padinhatteeri}, S., {$et~al$.} 2025,
  \solphys, 300, 30

\bibitem[{{Upendran} {$et~al$.}(2022){Upendran}, {Tripathi}, {Mithun},
  {Vadawale}, \& {Bhardwaj}}]{2022ApJ...940L..38U}
{Upendran}, V., {Tripathi}, D., {Mithun}, N.~P.~S., {Vadawale}, S., \&
  {Bhardwaj}, A. 2022, \apjl, 940, L38

\bibitem[{{Vadawale} {$et~al$.}(2014){Vadawale}, {Shanmugam}, {Acharya},
  {Patel}, {Goyal}, {Shah}, {Hait}, {Patinge}, \&
  {Subrahmanyam}}]{2014AdSpR..54.2021V}
{Vadawale}, S.~V., {Shanmugam}, M., {Acharya}, Y.~B., {$et~al$.} 2014, \asr,
  54, 2021

\bibitem[{Vadawale {$et~al$.}(2021)Vadawale, Mithun, Mondal, Sarkar, Janardhan,
  Joshi, Bhardwaj, Shanmugam, Patel, Adalja, Goyal, Ladiya, Tiwari, Singh, \&
  Kumar}]{Vadawale2021}
Vadawale, S.~V., Mithun, N. P.~S., Mondal, B., {$et~al$.} 2021, \apjl, 912, L13

\bibitem[{{Valluvan} {$et~al$.}(2024){Valluvan}, {Goyal}, {Jain}, {Samantaray},
  {Sarwade}, \& {Sankarasubramanian}}]{2024SoPh..299....8V}
{Valluvan}, A.~B., {Goyal}, A., {Jain}, D., {$et~al$.} 2024, \solphys, 299, 8

\bibitem[{Warmuth \& Mann(2016)}]{Warmuth2016}
Warmuth, A., \& Mann, G. 2016, \aap, 588, A116

\end{thebibliography}
\end{document}